\documentclass[aps,prl,twocolumn,superscriptaddress,floatfix]{revtex4-2}
\usepackage{graphicx}
\graphicspath{{figure file fold path}}
\usepackage[dvipsnames,usenames]{color}
\usepackage{amsmath}
\usepackage{amssymb}
\usepackage{amsthm}
\usepackage{mathrsfs}
\usepackage{ragged2e} 
\usepackage{tabularx}
\usepackage{multirow}

\begin{document}

\title{Polarization-mediated correlations and threshold sensitivity to truncation in nanolasers}

\author{Tao Wang}
\affiliation{State Key Laboratory of Integrated Service Networks, School of Telecommunications Engineering, Xidian University, Xi'an 710071, China}
\author{Lei Ying}
\affiliation{School of Physics and Zhejiang Key Laboratory of Micro-nano Quantum Chips and Quantum Control, Zhejiang University, Hangzhou 310027, China}
\author{Francesco Papoff}
\affiliation{Department of Physics, University of Strathclyde, 107 Rottenrow, Glasgow G4 0NG, UK}

\date{\today}

\begin{abstract}
The cumulant expansion is widely used to estimate expectation values in systems such as nanolasers containing tens to hundreds of quantum emitters. However, predictions from truncated models can depend strongly on the truncation order. Here, we derive a compatibility condition for assessing the accuracy of models retaining coherent variables and introduce an experimentally verifiable test of their validity when estimating finite-sample averages. Most importantly, we define a residual to quantify truncation errors and show that convergence with increasing order is not necessarily monotonic. In particular, including three-particle correlations substantially reduces the predicted coherence threshold and changes the associated bifurcation compared with the two-particle model. The relative residual of the dominant slow variable drops from approximately 100\% to 1\%, reflecting the inclusion of polarization-mediated long-range correlations discarded by the lower-order closure. These results establish a quantitative approach to testing low-order cumulant truncations that can be extended to other systems.
\end{abstract}

\maketitle

\section{Introduction}
\label{sec:intro}
The description of an open quantum many-body system near a nonequilibrium threshold frequently relies on a cumulant (cluster) expansion. In this approach, the infinite hierarchy of equations of motion for correlation functions is closed by setting the connected cumulants above a certain order to zero. Such closures (including mean-field and Gaussian approximations) are justified only whenever the discarded cumulants are parametrically small, e.g., $O(1/N)$ or $O(1/\gamma)$~\cite{Kampen1981, Kira2008}. Convergence with the truncation order remains an open question, especially near a bifurcation, where both the threshold and the nature of the bifurcation itself may depend on the number of equations retained---as is also seen in modal expansions in hydrodynamics~\cite{Franceschini1988, Curry1984}. Determining when a low-order closure fails, and identifying the quantitative criterion, is a general methodological question, of which the present work provides a concrete answer.

The nanolaser threshold is considered as an ideal testbed for this question. Operating in the few-photon regime with an ultra-small cavity, it exhibits strong quantum fluctuations yet retains collective behavior. Cumulant expansions with the expectation values of all coherent variables, such as field and
polarization, set to zero have been extensively used to model quantum effects in nanolasers~\cite{Gies2007, Leymann2013, Leymann2014, Kreinberg2017}. As a result of neglecting coherent variables in expectation values, a choice justified by the phase invariance of these models, coherence does not appear at two-particle order~\cite{Carroll2023}, but instead requires four-particle terms. By contrast, two-particle cumulant expansions that retain only field and polarization~\cite{Carroll2021} or all coherent variables~\cite{Papoff2025} predict the emergence of coherence through different bifurcations and thresholds.

\begin{figure}[t]
\includegraphics[width=8.4cm]{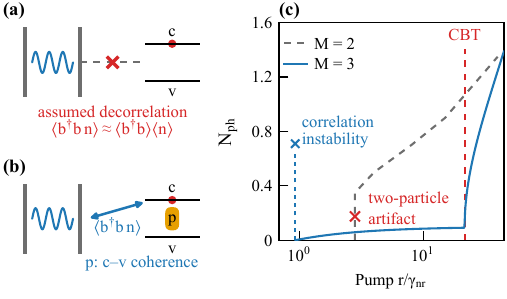}
\caption{Physical mechanism of the truncation failure. (a) The \(M=2\) closure assumes decoupled photon and emitter populations, \(\langle b^\dagger b n\rangle \approx \langle b^\dagger b\rangle\langle n\rangle\). (b) The fast polarization \(p\) mediates a strong long-range correlation \(\langle b^\dagger b n\rangle\). (c) Restoring this correlation at \(M=3\) removes the spurious saddle-node: the nonlasing solution first becomes unstable at \(r\approx0.92\,\gamma_{\rm nr}\) via a correlation mode, while the classical coherent-field threshold is pushed to \(r\approx21.6\,\gamma_{\rm nr}\).}
\label{fig:concept}
\end{figure}

In this paper we derive a compatibility test to assess the accuracy of truncated expectation value models that retain coherent variables and a systematic test to determine the convergence of the truncation and the nature of the bifurcation. Fig.~\ref{fig:concept} illustrates the mechanism: the $M=2$ closure artificially decouples the photon--population correlation (Fig.~\ref{fig:concept}(a)), whereas the fast polarization in reality mediates a strong long-range correlation (Fig.~\ref{fig:concept}(b)). Restoring this at the $M=3$ order removes the spurious saddle-node: the nonlasing solution first becomes unstable at a lower pump through a coherent correlation mode (consistent with the stochastic model), while the classical coherent-field threshold is shifted to a much higher pump (Fig.~\ref{fig:concept}(c)).

Here, we resolve this discrepancy by subjecting the two-particle truncation to a quantitative closure test. Working directly from the light--matter Hamiltonian, we extend the hierarchy to three-particle order (retaining 35 three-particle observables and discarding only the four-particle connected cumulants). We then evaluate the residual $R_{i}\equiv F_{i}^{(3)}(\mathbf{x}^{(2)})$, which is given by the right-hand side of the three-particle model evaluated using the two-particle approximated values. A nonvanishing residual directly quantifies the self-consistency error made by the truncation at the point of its own prediction. Significantly, this non-perturbative test requires only the explicit analytical form of the right-hand side, without solving the fixed point.

We find that the residual is $O(1)$--$O(10)$ at the predicted saddle-node and grows monotonically with the pump, following the scaling $R\propto g^{2}N_{\rm ph}E_{2}/\gamma$. This demonstrates that the truncation fails whenever the collective coupling $C_{\rm coll}=Ng^{2}/(\gamma\gamma_{c})$, which is the mesoscopic emitter number $N$ times the standard single-emitter cooperativity, $C=g^{2}/(\gamma\gamma_{c})$~\cite{Thompson1992}, is of order unity---precisely the few-photon threshold regime. Crucially, a three-particle fixed-point analysis shows that the saddle-node is not reproduced: the coherent-field mode $B$ exhibits no instability at $r\approx2.8\,\gamma_{\rm nr}$. Instead, a $\langle b^{\dagger}n\,n\rangle$ correlation becomes unstable at a lower pump, identifying the saddle-node as a two-particle truncation prediction not confirmed at the next order. The three-particle coherent-field (classical) threshold is subsequently pushed to a much higher pump, $r \approx 21.6 \gamma_{nr}$. This classical threshold is distinct from the smooth coherence onset of the stochastic rate-equation method.

These results establish a concrete, checkable criterion for the reliability of a low-order cumulant closure near a nonequilibrium threshold, expressed in the main text as the dimensionless relative residual $\epsilon\ll1$, with the residual scaling $R\propto g^{2}N_{\mathrm{ph}}E_{2}/\gamma$. Furthermore, a four-particle ($M=4$) closure test demonstrates that the three-particle slow-variable closure is accurate to $\sim1\%$ (at $N=25$ on the nonlasing solution and see the Supplementary Material for details), which is a hundredfold improvement over the $\sim100\%$ two-particle residual. This proves that the failure is specific to the two-particle truncation rather than to the cumulant expansion itself. While a definitive settlement of the physical threshold still requires a $M=4$ fixed-point solve or a full stochastic calculation, our work provides a rigorous benchmark. As a by-product, we correct a sign discrepancy in the previously published two-particle equations.

\section{Model and cumulant hierarchy}
\label{sec:model}
The system consists of a single lasing mode, with annihilation operator $b$, coupled to $N$ identical two-level emitters, with dissipation and an incoherent pump (see Supplementary Material for the Hamiltonian and equations of motion). Let $c$ be the emitter lowering operator and
\begin{equation}
n\equiv\langle c^{\dagger}c\rangle,
\end{equation}
as the excited-state population per emitter (identical for all emitters by symmetry), so that the population inversion per emitter is
\begin{equation}
w=2n-1.
\end{equation}
For the \(N\)-emitter ensemble, the total excited population is \(Nn\) and the total inversion is \(W=2Nn-N\). The photon number is
\begin{equation}
N_{\mathrm{ph}}\equiv\langle b^{\dagger}b\rangle.
\end{equation}

In operator products such as \(\langle b^{\dagger}bn\rangle\), \(n\) is shorthand for \(c^{\dagger}c\); its expectation value is the variable \(n\). The Heisenberg equations generate an infinite hierarchy of expectation-value equations for the observables. At second order, all three-particle connected cumulants are set to zero. The three-particle expectation values are then expressed through the one- and two-particle ones by the decorrelation rule

\begin{equation}
\begin{split}
\langle O_{i}O_{j}O_{k}\rangle_{\mathcal D}
={}&\langle O_{i}\rangle\langle O_{j}O_{k}\rangle
+\langle O_{j}\rangle\langle O_{i}O_{k}\rangle\\
&+\langle O_{k}\rangle\langle O_{i}O_{j}\rangle
-2\langle O_{i}\rangle\langle O_{j}\rangle\langle O_{k}\rangle,
\end{split}
\label{eq:S6}
\end{equation}
The resulting closed system consists of twelve equations for \(B, M, n, \langle b^{\dagger}b\rangle, \langle bp\rangle, \langle bn\rangle, \langle bb\rangle, \langle bm\rangle, E_{1}\equiv\langle pm\rangle, E_{2}\equiv\langle nn\rangle, E_{3}\equiv\langle mn\rangle, E_{4}\equiv\langle mm\rangle\); the full set is given in the Supplementary Material.

\section{Coherent variables}
\label{sec:coherent_variables}
Retaining coherent variables in phase-invariant systems is physically justified for two main reasons. First, because typical nanolaser cavities have dimensions comparable to the laser wavelength, spontaneous emission resonant with the laser frequency gives rise to a field that is partially coherent across the cavity. Second, when expectation values are estimated from finite averages over repeated runs or realizations with random initial conditions, the averaged coherent amplitudes are not identically zero, and averaging generally does not cancel the phase-invariant coherence functions \(g^{(1)}\) and \(g^{(2)}\), as reported for quantum-dot micropillar lasers~\cite{tempel2011}. In this context, initializing coherent variables with small but finite values provides a practical modeling prescription that can be experimentally tested, as it predicts a coherence build-up time \(\tau_{\text{build}} = \ln(N_{\mathrm{ex}})/(2\alpha)\), where \(N_{\mathrm{ex}}\) is the number of measures included in the average and \(\alpha\) is the dominant instability rate (see Supplementary Material). In the limit of infinite \(N_{\mathrm{ex}}\), when finite averages become exact expectation values, the build-up time becomes infinite and coherent variables are vanishingly small at finite times, a result consistent with phase invariance.

As to the validity of nonlinear models with coherent variables, in the limit of large \(N_{\mathrm{ex}}\) we can derive the compatibility condition
\begin{equation}
\Phi_t \left( \frac{1}{N_{\mathrm{ex}}} \sum_{i=1}^{N_{\mathrm{ex}}} x_i(0) \right) \approx \frac{1}{N_{\mathrm{ex}}} \sum_{i=1}^{N_{\mathrm{ex}}} \Phi_t(x_i(0)),
\label{eq:compatibility}
\end{equation}
where \(\Phi_t(x_i(0))\) is the solution of the truncated, nonlinear model at time \(t\) with initial conditions \(x_i(0)\) (see Supplementary Material). When \(x_i(0)\) are the initial states of independent experiments in phase-invariant systems, the coherent variables on both sides vanish. However, the incoherent variables do not, so the compatibility condition can be tested by comparing the values of the incoherent variables in the coherent solutions and the stationary incoherent solutions without performing the sum. This condition is very well approximated in all the models considered in this paper.

\section{Consistency check: embedding the two-particle solution in the three-particle hierarchy}
\label{sec:method}
To test the truncation we extend the hierarchy to three-particle order: the 35 three-particle observables (classified by photon number) are kept as dynamical variables, and only the four-particle connected cumulants are discarded, using the standard fourth-order decorrelation rule (see the Supplementary Material). The resulting closed system has 50 complex operator expectation values (100 real degrees of freedom).

The consistency check proceeds as follows. Let $\mathbf{x}^{(2)}$ denote a steady-state solution of the two-particle (TPM) system, $\mathbf{F}^{(2)}(\mathbf{x}^{(2)})=0$. We embed $\mathbf{x}^{(2)}$ into the three-particle space by assigning to every three-particle variable its second-order decorrelated value, Eq.~\eqref{eq:S6} (this is the unique embedding consistent with the truncation). We then evaluate the three-particle residual
\begin{equation}
R_{i} \equiv F^{(3)}_{i}\!\bigl(\mathbf{x}^{(2)}\bigr),
\label{eq:resid}
\end{equation}
where $F^{(3)}$ is the right-hand side of the three-particle equations. If the two-particle truncation were exact, $R_{i}$ would vanish. A nonvanishing $R_{i}$ therefore measures, to leading order in the discarded cumulants, the error made by the truncation at the point of the two-particle prediction. Crucially, this test requires only the evaluation of $F^{(3)}$, not the solution of the three-particle fixed point.

The parameters follow Ref.~\onlinecite{Papoff2025} (Fig.~1): $g=70$, the emitter polarization decay rate $\gamma=10^{4}$, the cavity decay rate $\gamma_{c}=10$, the nonradiative decay rate $\gamma_{\rm nr}=1$ (with all rates in units of $\gamma_{\rm nr}=10^{9}\,\mathrm{s}^{-1}$), $\gamma_{\rm nl}=0$, and $N=25$, for which the collective coupling is $C_{\rm coll}=Ng^{2}/(\gamma\gamma_{c})=1.225$. The two-particle steady states (nonlasing and lasing branches) are obtained by Newton iteration with pump-parameter continuation; the lasing branch exhibits the saddle-node at $r/\gamma_{\rm nr}\approx2.8$ reported in Ref.~\onlinecite{Papoff2025}.

\section{Results}
\label{sec:results}
\begin{table}[t]
\caption{Truncation residual of the two-particle lasing solution evaluated in the $M=3$ hierarchy ($N=25$, $C_{\rm coll}=1.225$). $R(E_2)$, \(R(\langle b^\dagger b n\rangle)\), and \(R(\langle nnn\rangle)\) are the residuals of the corresponding equations; \(R_{\max}\) is the maximum over all 16 slow residuals. Rates are in units of \(\gamma_{\rm nr}\) (\(g=70\), \(\gamma=10^4\), \(\gamma_c=10\)). The first row (\(r/\gamma_{\rm nr}=2.8\)) is the saddle-node; below it, the lasing branch does not exist.}
\label{tab:resid}
\begin{ruledtabular}
\renewcommand{\arraystretch}{1.32}   
\setlength{\tabcolsep}{5pt}
\begin{tabular}{@{}r r r r r r@{}}
\multicolumn{1}{c}{$r/\gamma_{\mathrm{nr}}$} &
\multicolumn{1}{c}{$|B|$} &
\multicolumn{1}{c}{$R(E_{2})$} &
\multicolumn{1}{c}{$R(\langle b^{\dagger}b\,n\rangle)$} &
\multicolumn{1}{c}{$R(\langle nnn\rangle)$} &
\multicolumn{1}{c}{$R_{\max}$}\\
\hline
\textbf{2.8}   & \textbf{0.065} & \textbf{1.30}  & \textbf{10.30}  & \textbf{2.21}   & \textbf{10.3}\\
3.0   & 0.142 & 1.34  & 10.40  & 2.31   & 10.4\\
5.0   & 0.444 & 1.72  & 11.10  & 3.46   & 23.5\\
12.0  & 0.839 & 3.07  & 12.50  & 7.16   & 54.2\\
25.0  & 1.181 & 6.07  & 17.53  & 15.15  & 83.7\\
50.0  & 1.479 & 12.28 & 32.20  & 31.70  & 106.3\\
100.0 & 1.779 & 27.56 & 71.73  & 72.66  & 125.6\\
200.0 & 2.096 & 75.55 & 187.97 & 202.01 & 351.4\\
\end{tabular}
\end{ruledtabular}
\end{table}

Table~\ref{tab:resid} shows the residual of the $M=2$ lasing solution evaluated in the $M=3$ hierarchy. At the saddle-node ($r/\gamma_{\rm nr}=2.8$), the residuals $R(\langle b^{\dagger}b\,n\rangle)=10.3$ and $R(E_{2})=1.30$ are neither $O(1/N)=0.04$ nor $O(1/\gamma)=10^{-4}$. To make this test dimensionless and unit-independent, we define the relative residual
\begin{equation}
\epsilon\equiv \frac{|R|}{\gamma_{\mathrm{dec}}},
\label{eq:epsdef}
\end{equation}
where \(\gamma_{\mathrm{dec}}\) is the retained linear decay rate of the corresponding equation; \(\epsilon\) is dimensionless by construction. For \(\langle b^{\dagger}b\,n\rangle\), this relative residual reaches \(\epsilon\simeq1.0\) (100\%) at the saddle-node, indicating that the discarded cumulants produce forces of the same order as the retained terms. Using the scaling Eq.~\eqref{eq:scaling} in Eq.~\eqref{eq:epsdef}, this can be written as
\begin{equation}
\epsilon\simeq \frac{48\,g^{2}N_{\mathrm{ph}}E_{2}}{\gamma\gamma_{\mathrm{dec}}}
\equiv 48\,\eta_{\mathrm{dec}},
\qquad
\eta_{\mathrm{dec}}\equiv \frac{g^{2}N_{\mathrm{ph}}E_{2}}{\gamma\gamma_{\mathrm{dec}}},
\end{equation}
with \(\eta_{\mathrm{dec}}\) dimensionless. For the dominant slow mode, \(\gamma_{\mathrm{dec}}\simeq\gamma_c=10\), so
\(\epsilon\simeq48\,\eta\) with
\(\eta\equiv g^{2}N_{\mathrm{ph}}E_{2}/(\gamma\gamma_c)\); using the fitted slope gives \(\epsilon\simeq85\,\eta\).

\begin{figure}[t]
\includegraphics[width=8.4cm]{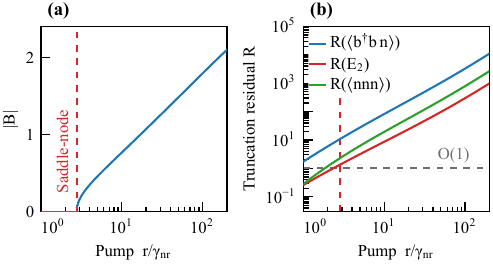}
\caption{(a) Two-particle lasing amplitude \(|B|\) versus pump, showing the first-order saddle-node at \(r\approx2.8\,\gamma_{\rm nr}\). (b) Truncation residual \(R\) of the two-particle nonlasing solution evaluated in the three-particle equations. The residual grows monotonically with pump on both branches, showing that the \(M=2\) truncation fails precisely where bistability is predicted.}
\label{fig:resid}
\end{figure}

As shown in Fig.~\ref{fig:resid}(a), the $M=2$ model predicts a saddle-node at $r \approx 2.8\gamma_{\rm nr}$. However, the residual evaluated on both branches (Fig.~\ref{fig:resid}(b)) grows monotonically with pump, proving that the failure is structural and occurs precisely where bistability is predicted. While the dominant residual at the saddle-node is $\langle b^{\dagger}b\,n\rangle$ ($R_{\max}=10.30$), at higher pump it shifts to the three-photon moment $\langle b^{\dagger}b\,b\rangle$ and its conjugate. Thus, the threshold physics is governed by $\langle b^{\dagger}b\,n\rangle$, whereas the high-pump growth is dominated by photon-photon correlations.

\begin{figure}[t]
\includegraphics[width=8.4cm]{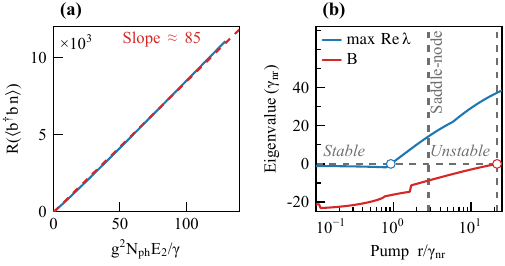}
\caption{(a) Truncation residual $R(\langle b^\dagger b n\rangle)$ versus the scaling variable $g^2 N_{\rm ph} E_2/\gamma$, confirming the linear scaling of Eq.~\eqref{eq:scaling}. (b) Stability spectrum of the $M=3$ nonlasing solution. The system first becomes unstable at $r\approx0.92\,\gamma_{\rm nr}$ (blue, correlation mode), earlier than the $M=2$ saddle-node ($r\approx2.8\,\gamma_{\rm nr}$); the $B$-mode crossing at $r\approx21.6\,\gamma_{\rm nr}$ denotes the later classical threshold.}
\label{fig:scalingstab}
\end{figure}

\emph{Origin and scaling.} The scaling is derived by identifying the dominant collective exchange term $24g\,\langle b\,n\,p\rangle$ in the $\langle b^{\dagger}b\,n\rangle$ equation, and evaluating $\langle b\,n\,p\rangle$ at leading order by the slow-slow factor $N_{\rm ph}E_{2}$, yielding the estimate 
\begin{equation}
\begin{split}
R\bigl(\langle b^{\dagger}b\,n\rangle\bigr)
&\approx 24g\,\langle b\,n\,p\rangle
\approx \frac{48\,g^{2}}{\gamma}\,N_{\rm ph}E_{2}\\
&\propto C_{\rm coll}\,\gamma_{c}\,N_{\rm ph}E_{2},
\end{split}
\label{eq:scaling}
\end{equation}
By contrast, the second-order decorrelation, Eq.~\eqref{eq:S6}, approximates the same three-particle object by the slow--fast factor $\langle b\,n\,p\rangle_{\mathcal D}\approx n\,\langle b p\rangle\simeq0.022$, which underestimates the actual value $\langle b\,n\,p\rangle\simeq0.14$ by
roughly a factor six. Thus the two-particle closure fails for non-small
$\eta\equiv g^{2}N_{\mathrm{ph}}E_{2}/(\gamma\gamma_{c})$, equivalently for non-small
$\epsilon\simeq48\,\eta$ ($\simeq85\,\eta$ with the fitted slope), i.e. in the few-photon threshold regime $C_{\mathrm{coll}}=O(1)$. Consequently, a two-particle cumulant truncation for nanolasers is reliable only in the limit where this criterion is satisfied. The linear scaling of Eq.~\eqref{eq:scaling} is verified in Fig.~\ref{fig:scalingstab}(a); the fitted slope
$\approx85$ exceeds the leading-order coefficient $48$ because the full $\langle b\,n\,p\rangle$ receives additional slow--slow contributions (in
particular $N_{\rm ph}\to N_{\rm ph}+1$ and the pump and back-reaction terms), but the proportionality $R\propto g^{2}N_{\rm ph}E_{2}/\gamma$ is robust.

To uncover the threshold of the $M=3$ hierarchy, we perform a linear stability analysis on the nonlasing solution of the $M=3$ hierarchy. As shown in Fig.~\ref{fig:scalingstab}(b), the coherent-field mode \(B\) exhibits no instability at the spurious $M=2$ saddle-node (\(r \approx 2.8\,\gamma_{\rm nr}\)) and remains stable (negative eigenvalue, red line). Instead, the nonlasing solution first becomes unstable via the coherent three-particle correlation mode \(\langle b^\dagger n n\rangle\) at a much lower pump (\(r \approx 0.92\,\gamma_{\rm nr}\)). This earlier onset, driven by a field-amplitude correlation, is qualitatively consistent with the lower threshold predicted by stochastic models. Meanwhile, the coherent-field \(B\) mode remains stable until \(r \approx 21.6\,\gamma_{\rm nr}\), identifying this much later pump as the classical coherent-field threshold, well above the initial correlation instability.

\begin{figure}[t]
\includegraphics[width=8.4cm]{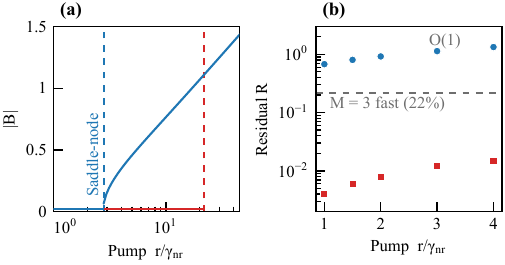}
\caption{(a) Coherent amplitude $|B|$ versus pump: the $M=2$ model lases at the spurious saddle-node $r\approx2.8\gamma_{\mathrm{nr}}$ (blue), whereas the $M=3$ model remains nonlasing until its classical $B$-mode threshold at $r\approx21.6\gamma_{\mathrm{nr}}$ (red); its earlier correlation instability ($r\approx0.92\gamma_{\mathrm{nr}}$) does not involve the coherent field. (b) Relative residual $\epsilon$ of the closure test: the $M=2$ residual of $\langle b^{\dagger}bn\rangle$ is $\sim100\%$, while the $M=3$ residual of the dominant slow correlation is $\sim1\%$.}
\label{fig:convthresh}
\end{figure}

\emph{Hierarchical convergence and the true threshold.} To rigorously validate that the \(M=3\) stability spectrum is not itself a truncation artifact, we extend the closure test to the four-particle (\(M=4\)) order.
Fig.~\ref{fig:convthresh}(a) compares the coherent amplitude \(|B|\) versus pump: the \(M=2\) model predicts a premature lasing transition at the spurious saddle-node \(r\approx2.8\gamma_{\rm nr}\), whereas the \(M=3\) closure removes this saddle-node and remains nonlasing until its classical \(B\)-mode threshold at \(r\approx21.6\gamma_{\rm nr}\); its earlier correlation instability at \(r\approx0.92\gamma_{\rm nr}\) does not involve the coherent field.
Fig.~\ref{fig:convthresh}(b) then tracks the convergence of the slow-variable closure: while the $M=2$ approach yields a $\sim100\%$ relative residual for the dominant correlation, the $M=3$ relative residual evaluated in the $M=4$ hierarchy drops to $\sim1\%$ and grows only slowly with pump.
This hundredfold improvement confirms that the $M=3$ hierarchy has essentially converged for the slow photon-population physics, and that its coherent-field threshold at $r\approx21.6\gamma_{\rm nr}$ is distinct from the smooth coherence onset of the stochastic rate-equation (StA) method. 

This establishes that the previously reported saddle-node is a specific two-particle prediction not confirmed at the next order, and the cumulant hierarchy converges once the polarization-mediated correlations are properly retained. 

\emph{Robustness.} The failure is not an isolated feature of $N=25$: continuing the lasing solution in the emitter number $N$ (Supplementary Material,
Sec.~robustness) shows that the two-particle model predicts a saddle-node lasing branch for all $N$, while the residual on the nonlasing solution at
$r=3\,\gamma_{\rm nr}$ grows monotonically with $C_{\rm coll}$. The two-particle truncation thus fails, and is unreliable for the saddle-node prediction, across the whole collective emitter range, with the validity boundary set by $g^{2}N_{\rm ph}E_{2}/\gamma$.

\section{Discussion and conclusion}
\label{sec:conclusion}
We have shown, by a quantitative closure consistency test, that the two-particle cumulant truncation of nanolaser theory fails at the laser threshold. The two-particle solution carries an $O(1)$--$O(10)$ residual in the three-particle equations, concentrated in the photon--population correlation $\langle b^{\dagger}b\,n\rangle$ and scaling as $R\propto g^{2}N_{\rm ph}E_{2}/\gamma$. Consequently the saddle-node bistability reported for the two-particle model is \emph{not supported} by the truncation and is likely a truncation-induced prediction not confirmed at the next order. A definitive settlement requires solving the three-particle (or higher) hierarchy or a stochastic calculation.

To settle this, we have solved the three-particle fixed point by pump continuation from low pump (Supplementary Material, Sec.~M3-fixed). The nonlasing solution remains physical ($0<n<1$, $N_{\rm ph}>0$) for all $r$ up to $r=25\,\gamma_{\rm nr}$, though it becomes \emph{linearly unstable} to a correlation mode above $r\approx0.92\,\gamma_{\rm nr}$ (it is physical but unstable in $0.92\lesssim r/\gamma_{\rm nr}\lesssim25$). A linear-stability analysis of the \emph{full 50-variable} three-particle system shows that the coherent-field mode $B$ has a negative eigenvalue for all $r$ up to $r\approx21.6\,\gamma_{\rm nr}$ (it rises from $-16$ at $r=\gamma_{\rm nr}$ to $-7$ at $r=4\,\gamma_{\rm nr}$ to $-0.26$ at $r=20\,\gamma_{\rm nr}$, crossing zero at $r\approx21.6\,\gamma_{\rm nr}$, hence $-8.8$ at the saddle-node $r=2.8\,\gamma_{\rm nr}$): there is \emph{no} lasing instability at
the two-particle saddle-node. Instead, the three-particle correlation $\langle b^{\dagger}n\,n\rangle$ becomes unstable at $r\approx0.92\,\gamma_{\rm nr}$. The two-particle saddle-node is therefore not confirmed by the $M=3$ closure: at three-particle order, the nonlasing solution first becomes unstable at $0.92\lesssim r/\gamma_{\rm nr}$ through the coherent $\langle b^{\dagger}n\,n\rangle$ mode. This indicates that the true threshold in the $M=3$ model is likely lower than the $M=2$ saddle-node, which is qualitatively consistent with the earlier, smooth threshold of the stochastic rate-equation method~\cite{BundgaardNielsen2025}. However, we have not tracked the $\langle b^{\dagger}n\,n\rangle \neq 0$ branch past this bifurcation; whether it constitutes the physical lasing threshold or is itself a three-particle prediction not confirmed at the next order requires an $M=4$ solve or a stochastic calculation. The fact that this instability is driven by a field-amplitude correlation ($\langle b^{\dagger}n\,n\rangle$ contains the field operator $b^{\dagger}$) confirms the crucial role of coherent correlations even at the three-particle level. The coherent-field $B$ mode remains stable until a much higher pump ($r\approx21.6\,\gamma_{\rm nr}$, $n=0.871$), which corresponds to the classical gain-equals-loss condition ($n_{\rm th}=0.908$). This late classical threshold is a distinct physical quantity and should not be conflated with the initial quantum/correlation onset of lasing. 

Our result sharpens into a universal dimensionless validity criterion: a two-particle cumulant truncation is reliable only when
\begin{equation}
\epsilon\simeq48\,\eta\ll1,
\qquad
\eta\equiv\frac{g^{2}N_{\rm ph}E_{2}}{\gamma\gamma_{c}},
\label{eq:criterion}
\end{equation}
or $\epsilon\simeq85\,\eta\ll1$ using the fitted slope, i.e. when the three-particle correlation $\langle b\,n\,p\rangle$ is negligible. In the nanolaser threshold regime the residual is $R=O(1)$--$O(10)$, i.e. $\epsilon\simeq1$, so the truncation fails precisely where its most striking prediction, first-order bistability, lives. The criterion is generic: it depends only on the coupling, photon number, two-emitter population correlation, and the relevant cavity and polarization decay rates, and can be evaluated for other cumulant-based models without solving the higher-order hierarchy.

Beyond providing a specific validity criterion, the shift in the apparent threshold and the identification of a new correlation-driven instability at $M=3$ are not merely artifact corrections, instead, they reflect a general phenomenon in nonlinear dynamical systems, in which increasing the dimensionality of a truncated hierarchy fundamentally alters its bifurcation structure. Furthermore, the $M=3$ correlation onset at $r \approx 0.92\gamma_{\rm nr}$, lies closer to the earlier CIM threshold~\cite{BundgaardNielsen2025}, which provides a broader physical picture of how coherence emerges from finite-sample stochastic fluctuations.

Three final remarks. First, the test is non-perturbative in character but computationally inexpensive. Second, the four-particle ($M=4$) closure test
confirms that the failure is specific to the $M=2$ level: the relative residual drops to $\sim1\%$ for the dominant slow correlation (Fig.~\ref{fig:convthresh}(b)). Thus, the $M=3$ slow-variable closure is reliable, and fast polarization variables do not feed back at fourth order.
Third, the criterion is experimentally testable. For the parameters of Ref.~\onlinecite{Papoff2025}, at
$r=3\,\gamma_{\rm nr}$ we find $\eta\equiv g^{2}N_{\rm ph}E_{2}/(\gamma\gamma_{c})\simeq0.023$, so $\epsilon\simeq48\,\eta\simeq1.1$
(or $\epsilon\simeq85\,\eta\simeq2.0$ using the fitted slope), well above the $\epsilon\ll1$ validity requirement. Since $N_{\rm ph}$ and $E_{2}$ are measurable via $g^{(2)}(0)$, the validity of any device can be directly evaluated. In the bad-cavity limit, adiabatic elimination yields a classical gain-equals-loss threshold
$n_{\rm th}=0.908$ ($r\approx19.5\,\gamma_{\rm nr}$). The $M=2$ saddle-node occurs $\sim7\times$ too early ($n\simeq0.57$), while the $M=3$ $B$-mode crosses zero at $r\approx21.6\,\gamma_{\rm nr}$ ($n=0.871$), consistent with this classical threshold.

\acknowledgments
This work was partially supported by National Natural Science Foundation of China (Grant Nos. 62475206 and 61804036); Key Research and Development Plan of Shaanxi Province, China (Grant No. 2024GH-ZDXM-42).

\end{document}